# Efficient linear and quadratic approximation models for the Cell Switch-Off Problem in ultra-dense networks

Diego Rossit[1,2*] – Francisco Luna Valero[3,4]

Jesús Galeano-Brajones[5] – Javier Carmona-Murillo[5]

*[1]Departamento de Ingeniería, Universidad Nacional del Sur, Argentina*
*[2]INMABB UNS-CONICET, Argentina*
*[3]Departamento Lenguajes y Ciencias de la Computación, Universidad de Málaga, España*
*[4] ITIS Software, Universidad de Málaga, España*
*[5]Departamento de Ingeniería de Sistemas Informáticos y Telemáticos, Centro Universitario de Mérida, Universidad de Extremadura, España*

*Corresponding author: diego.rossit@uns.edu.ar

---

**Abstract**

The deployment of an extremely high number of base stations (BSs) is a widely recognized technology for meeting the expected performance of next-generation wireless networks (5G/B5G/6G), leading to what is known as ultra-dense networks (UDNs). However, UDNs have also become a major challenge regarding sustainability due to the energy consumption of such a high number of BSs. Among the different research lines proposed in the literature to address this issue, the selective deactivation of the cells installed in the BSs in periods of low traffic demand is considered in this work. It is an NP-complete non-linear optimization problem for which we are proposing two novel linear and quadratic approximations aiming at making them affordable for mathematical programming solvers. Computational experiments are conducted by comparing the approximated models and the original non-linear problem and using different solvers to evaluate their performance. The results suggest that the approximated models can obtain feasible solutions in reasonable computing times and are a promising research line. Finally, a prototype of a multi-objective metaheuristic that uses these approximated models as a local search operator is developed, and the preliminary results show a consistent enhancement over the canonical algorithm with an average improvement in the hypervolume quality indicator of 27.77%.

*Keywords:* Ultra-dense telecommunications networks; Cell Switch-Off Problem; combinatorial optimization; linear and quadratic approximation models; local search; hybrid metaheuristics

---

# 1. Introduction

In today's society, fast and reliable connectivity through telecommunication networks has become a fundamental need. The constant increase in the demand for wireless services has motivated the development of new generations of mobile networks (5G/B5G/6G), which has posed numerous challenges in the field of optimization. Among them, and due to the use of millimeter frequency bands that have considerably reduced the size of the cells, the network has been densified, i.e., it has to deploy a high number of base stations in the service area (Alaca et al., 2012), giving rise to what are called ultra-dense networks (UDNs) (Ge et al., 2016). Densification, however, also implies a high energy consumption of the system, especially in periods of low traffic demand, which is clearly incompatible with sustainability (Cheng et al., 2022). Different strategies have been studied for reducing the impact of energy consumption of UDNs, for example, new technological improvements (Usama and Erol, 2019), the integration of renewable sources of energy (Zhang et al., 2019) and collaborative strategies based on the internet of things (Chang et al., 2020).

Another strategy that can be used to reduce this energy consumption is the selective deactivation of cells in periods of low traffic demand, an approach already standardized by the industry. This strategy leads to defining an optimization problem where a subset of cells is switched off to save energy, which is known as the Cell Switch-Off (CSO), an NP-complete (Nondeterministic Polynomial-time complete) combinatorial optimization problem (González et al., 2016; Luna et al., 2018). Besides reducing the energy consumption, the CSO problem also seeks to provide an acceptable quality of service (QoS) provided to the User Equipement (UE), which must be assigned to the cells that remain active. In this study, network capacity is the key performance indicator considered to evaluate QoS in the CSO problem. While other QoS-related metrics exist, our approach focuses exclusively on capacity maximization, which is calculated by means of a non-linear expression that considers the actual bandwidth assigned to the wireless link and the signal quality in terms of the signal-to-interference-plus-noise ratio (SINR). Therefore, tackling the CSO leads to addressing a complex nonlinear multi-objective combinatorial problem. As solving this type of problems with exact methods is not affordable, existing works in the literature have implemented approximation algorithms such as heuristics and metaheuristics. Another strategy that has been used is to approximate the original problem with another problem based on mathematical programming which is more manageable to be tackled by exact solvers. Moreover, the solution of the approximation problem must still be a feasible (hopefully also near-optimal) solution of the original problem.

In this regard, this work contributes to the domain of the CSO problem with the proposal of novel linear and quadratic programming models to approximate the QoS-related problem objective, i.e., the maximization of the capacity provided to the UEs. It is known that the resources needed for addressing strong non-linear programming are larger than linear and quadratic problems. These resources may include computation time, since nonlinear combinatorial problems often require more time than linear problems, or the use of less mature solvers, since linear models have stronger theory and more advanced solvers (Glover and Woolsey, 1974; Lee and Leyffer, 2011). Therefore, developing linear and quadratic models can help to tackle the amount of resources needed, and still reaching sufficiently good solutions. In this sense, we compare several linear and quadratic approximation models in realistic instances to select the more promising models. Furthermore, different commercial and open-source solvers are tested to solve these models in order to analyze their performance. Results showed that future research within this line is promising because the approximations are able to find feasible solutions in instances in which the non-linear model cannot.

A complementary goal of this work is to develop a matheuristic algorithm (Boschetti and Maniezzo, 2022) for the CSO problem that incorporate the best of the analyzed models as a local search within a multi-objective evolutionary algorithm. To the best of our knowledge, such an approach has not been found in the problem-related literature. However, as the size of realistic instances (over a thousand variables) is not affordable for exact methods even with these approximations, the proposed local search operates by fixing a given set of the decision variables in a solution (i.e., a set of cells switched either on or off) and running the exact solver the remaining ones, i.e., a smaller subproblem is generated and solved. The procedure to select which variables undergo optimization lies in picking up the cells installed in those BSs that are located on a randomly chosen portion of the service area, aiming at guaranteeing spatial continuity of the induced changes on the target solution. Preliminary experiments conducted have shown that the proposed matheuristic is able to integrate properly into the search the information enclosed into optimal solutions of the subproblems computed by the exact solvers.

Thus, the main contributions of this article are summarized as follows:

i) the development of linear and quadratic mathematical models to approximate the original non-linear formulation of the CSO problem, providing a viable alternative with reduced computational complexity;

ii) a comprehensive computational experimentation to evaluate the effectiveness of the proposed models in approximating the non-linear formulation, considering the trade-off between accuracy and computational efficiency;

iii) the implementation of a prototype to assess the feasibility of integrating one of the proposed models as a local search operator within a matheuristic framework to solve a bi-objective CSO problem which aims at both maximizing the QoS and reducing the energy consumption.

The rest of the paper is structured as follows. Section 2 describes the main related work. Section 3 describes the ultra-dense network model that is used. Section 4 presents the non-linear mathematical formulation, the linear and quadratic approximated models, and the proposed resolution approach. Section 5 presents the computational experimentation including the implementation details, the description of instances and the main numeric results of the comparison of the approximated models and the prototype metaheuristic with local search for addressing the problem. Finally, Section 6 discusses the main conclusions and outlines the future research lines.

## 2. Related work

The CSO problem has been studied by many authors in the recent literature. For updated comprehensive reviews refer to Alamu et al. (2020), Alzubaidi et al. (2022), and Han et al. (2016).

As a known NP-complete problem (González et al., 2016), few works have used exact methods to deal with the CSO. Among them, the work of Dolfi et al. (2017) proposed a mixed-integer quadratic mathematical programming model in an implicit dynamic bi-objective CSO problem that aims at minimizing the power consumption and the numbers of times the cells are switched on/off in a weighted fashion. In another work, Ahmed et al. (2021) used a mixed-integer linear programming to minimize the energy consumption in a CSO problem in a reduced dynamic problem in which the UE assignment to cells is not given beforehand.

As aforementioned, due to the complexity of CSO other authors have used heuristics approaches for preprocessing to reduce the computational complexity and make the problem tractable to be solved by means of mathematical programming. For example, Ding et al., (2020) proposed a clustering strategy based on the idea that usually when a cell is switched off neighboring cells are usually required to increase transmitting power to enlarge their coverage and compensate the UEs. Thus, they decomposed the global problem finding promising cells to be disconnected among those that have a light transmission load. Then, they form a cluster with surrounding cells, and they solved a relaxed CSO problem for this group of cells in which integer variables are considered continuous. They applied this process of forming clusters around slightly loaded cell iteratively until there are not any suitable cells to switch off. Li et al. (2018) also used a clustering approach but different strategy considering for forming the clusters the degree of interference among cells, trying to choose cells that interfere with each other in the same cluster. The optimization problem within each cluster is addressed with a particle swarm metaheuristic algorithm. Lai et al. (2018) also proposed a clustering algorithm. However, contrary to Ding et al. (2020), the clusters are formed around heavily loaded cells. Then, for each cluster a constructive heuristic is applied to propose a feasible solution of the local CSO problem. Finally, a refinement is performed by applying an inter-cluster procedure that aims at shutting down light loaded cells near the clusters frontiers and transfer the UEs to nearby cells from other clusters.

Other works have addressed this problem by means of metaheuristics approaches. For example, Luna et al. (2018) proposed two multiobjective evolutionary algorithms - the NSGA-II and MOCell- to solve the problem when considering two objectives: the maximization of the QoS provided to UEs and the minimization of the power consumption. Later, in Luna et al., (2020) they tested their algorithms on dynamic versions of the CSO, i.e., when there are several periods of time in the planning horizons and, thus, the cells can be deactivated/activated several times. In their posterior work of Galeano-Brajones et al. (2023) the authors performed further research for specific operators to enhance the proposed metaheuristics. Then, recently Fourati et al. (2022) proposed a genetic algorithm and a particle swarm to address this problem. The genetic algorithm outperforms the particle swarm in the computational experimentation on realistic instances.

As has been demonstrated in the analyzed related works, the significance of high-performance algorithms in addressing this complex optimization problem cannot be overstated, with metaheuristics often standing out as the most effective methods. In general, when developing a metaheuristic, emphasis should be placed on simplicity, both in terms of conceptualization and practical implementation (Hussain et al., 2019). Furthermore, it should lead to algorithms that demonstrate effectiveness in solving many types of problems. In this regard, if metaheuristics are seen as mere frameworks for guiding problem-specific heuristics, the ideal scenario arises when the metaheuristic can function without relying on any problem-dependent knowledge. However, the pursuit of enhanced performance has led to increasingly sophisticated metaheuristics, sidelining the ideal case (Lourenço et al., 2019). Consequently, to achieve state-of-the-art results, metaheuristic algorithms now require the integration of problem-specific knowledge. In the many applications of the literature, the use of problem-specific local search operators has emerged as a viable strategy to augment metaheuristic performance (Rego & Glover, 2007). Local search is the basis of many heuristic methods for combinatorial optimization problems and is a fundamental element in hybrid metaheuristics, which have been proven to be efficient in addressing combinatorial optimization problems (Blum et al., 2011). Alone, local search is a simple method for finding good approximate solutions in a small part of the search space (Voudouris et al., 2010). Initially, local search operators were dominated by guided heuristics. However, with the advancement of mathematical modelling, mathematical programming has also been implemented as local search operators giving birth to what is known as matheuristics (Boschetti and Maniezzo, 2022). Among these, is the resolution of relaxed versions of the problem with mathematical programming (Raidl & Puchinger., 2008). For example, Capitanescu et al. (2017) applied a linear programming directed local search in a hybrid metaheuristic in a problem of drinking water production. In the context of a Capacitated Facility Location Problem, Lagos et al. (2016) proposed using a MIP model to solve small subproblems –composed by a subset of facilities- and insert them in the global solution if a reduction in the overall cost is achieved. However, as far as we are concerned this is the first work in which a local search operator based on mathematical programming is used to hybridized a metaheuristic algorithm for the CSO.

Thus, revising the related literature, we consider that there is room for new methodologies to address this relatively new optimization problem in the field of operations research, which is the CSO problem. While previous studies have focused on various optimization approaches for the CSO problem, they have not fully explored the potential of using linear and quadratic mathematical programming models as viable alternatives to tackle the CSO problem, or its integration as local search operators within metaheuristics. In this sense, this article contributes two linear models and two quadratic models and a matheuristic based on NSGA-II, which is able to improve upon previous results.

## 3. Ultra-dense network model

In this work, we applied the network model developed in Luna et al. (2018, 2020) (see Appendix A for details on the notation). As aforementioned, the CSO problem in UDNs is the problem that arises in the context of modern networks that require a large set of antennas or cells in order to provide a good QoS to the UEs. However, maintaining all these cells switched on during all day long can be expensive in terms of energy consumption. Thus, different approaches have been devised to plan which cells switch on according to the demand and how to assign UEs to these cells. Selecting which cell to switch on and how to assign UEs to maximize the QoS provided to the citizens is a complex combinatorial problem. The QoS provided to a group of UEs $\boldsymbol{\mathcal{U}}$ can be measured through the total capacity (Luna et al., 2018):

$$Capacity[bps] = \sum_{u \in \mathcal{U}} bw_u[Hz] \; log_2(1 + SINR_u) \tag{1}$$

where $bw_u$ and $SINR_u$ are the bandwidth and signal to interference plus noise ratio provided to the UE $u$, respectively. The $SINR_u$ can be calculated as the relation between the power that receives the UE from the cell to which is connected ($Pr_c$) and the sum of the interference power (i.e., the power of the cells that are activated and work in the same frequency of the cell to which the UE is connected -$\sum_{c' \in \mathcal{C}(c)} Pr_{uc'} -$) and the noise power ($Pn_c$) as expressed in Eq. (2).

$$SINR_u = \frac{connected\ cell\ power}{interference\ power + noise\ power} = \frac{Pr_c}{\sum_{c' \in \mathcal{C}(c)} Pr_{uc'} + Pn_c} \tag{2}$$

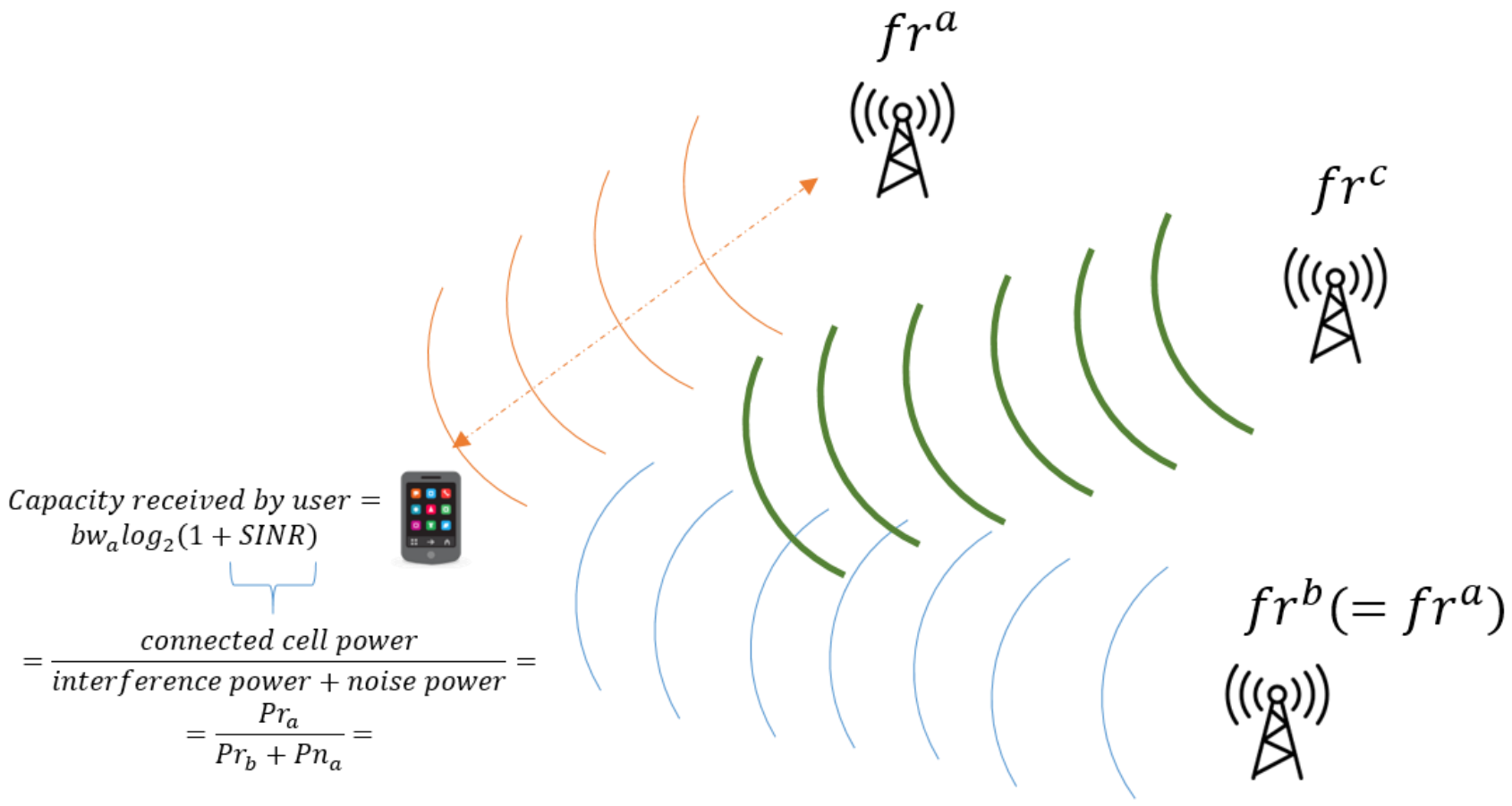

Figure 1. Conceptual diagram of the interference problem.

Figure 1 illustrates the interference problem. In this diagram, a user is located near three different cells: cells $a, b$, and $c$. Cells $a$ and $b$ operate at the same frequency ($fr^a = fr^b$), while cell $c$ operates at a different frequency $fr^c$. If user connects to cell $a$ -because provides the largest capacity- the actual capacity received will depend on the bandwidth of that cell ($bw_a$) and the ratio $SINR$. The $SINR$ is influenced by the noise power of cell $a$ ($Pn_a$) and the interference power received from cell $b$ ($Pr_b$), since it operates at the same frequency as the connected cell $a$.

The connected cell power is linked to the power received by the UE. Luna et al. (2020) defined the received power at the UE location ($Pr$) as:

$$Pr[dBm] = Pt[dB] + PLoss[dB] \tag{3}$$

where $Pt$ is the transmitted power in dBm and $PLoss$ is the global signal losses, which depends on the given propagation region and is computed as:

$$PLoss[dB] = GA + PA \tag{4}$$

where $GA$ is the total gain of both antennas and $PA$ are the transmission losses in space. $PA$ can be computed as:

$$PA[dB] = \left(\frac{\lambda}{4\pi d}\right)^K \tag{5}$$

where $d$ is the Euclidean distance to the corresponding sector at the SBS and $K$ is the exponent loss.

Then $noise\ power$ ($Pn$) of the cell $c$ can be calculated as

$$Pn[dBm] = -174 + 10log_{10}\ BW[Hz] \tag{6}$$

where $BW$ is the bandwidth of the cell, defined by convention as 5% of the cell operating frequency (Luna et al., 2018, 2020).

## 4. Mathematical formulation and its new approximation models

To present the mathematical model the following sets, already mentioned in the previous Sections, are considered:

- A set $\mathcal{C}$ of available cells in the BSs;
- A set $\mathcal{U}$ of UEs;

For each cell $c$, we also define a subset $\mathcal{C}(c)$ that includes all cells that operate at the same frequency (not including the cell itself -cell $c$-) in order to calculate the interference power. As it is performed in Luna et al. (2018, 2020), UEs are assigned to the activated cell that has the highest signal to interference plus noise ratio ($SINR$). This is a common practice in similar works (Andrews et al., 2014) since the capacity formula (Eq. (1)) is positively associated with the $SINR$. Then, we define the following variables:

- $a_{uc}$ (binary) 1 if UE $u \in \mathcal{U}$ is connected to cell $c \in \mathcal{C}$, 0 otherwise;
- $s_c$ (binary) 1 if cell $c \in \mathcal{C}$ is activated, 0 otherwise;
- $SINR_u$ (continuous) is the $SINR$ obtained for the UE $u \in \mathcal{U}$;

and the following parameters:

- $BW^c$ indicating the bandwidth of the cell $c \in \mathcal{C}$;
- $Pr_{uc}$ indicating the power received by the UE $u \in U$ from cell $c \in \mathcal{C}$;
- $Pn_c$ indicating the noise power of the cell $c \in \mathcal{C}$;

As previously mentioned, the capacity provided to each UE is based on the assigned bandwidth. This work continues with the proposal of Luna et al. (2018), where as a simplification, each UE assigned to the same cell is given the same bandwidth. Therefore, if a UE $u \in \mathcal{U}$ is connected to a cell $c \in C$, this UE receives:

$$bw_u = \frac{BW^c}{\sum_{u \in U} a_{uc}} \tag{7}$$

Thus, the non-linear model which aims at optimizing the capacity given to UEs can be formulated as follows:

$$Max \sum_{u \in \mathcal{U}} a_{uc} \frac{BW^c}{\sum_{u \in U} a_{uc}} log_2(1 + SINR_u) \tag{8}$$

Subject to:

$$SINR_u = \sum_{c \in C} \frac{Pr_{uc} a_{uc}}{\sum_{c' \in \mathcal{C}(c)} Pr_{uc'} s_{c'} + Pn_c}, \forall\, u \in \mathcal{U} \tag{9}$$

$$\sum_{c \in C} a_{uc} = 1, \qquad \forall\, u \in \mathcal{U} \tag{10}$$

$$\sum_{u \in \mathcal{U}} a_{uc} \leq |U| s_c, \qquad \forall\, c \in \mathcal{C} \tag{11}$$

$$SINR \geq 0, \qquad a, s \in \mathcal{B} \tag{12}$$

Regarding the objective function of the problem, Eq. (8) aims at maximizing the capacity provided to the UEs. Regarding the constraints, Eq. (9) calculates the $SINR$ received by each UE from the cell to which it is connected. The $SINR$ is calculated considering only the other active cells that work in the same frequency. Finally, Eq. (10) establishes that a UE is connected to only one cell and Eq. (11) establishes that a UE can only be connected to a cell that is active. Eqs. (8)-(11) conform the non-linear model called NLP model hereafter.

## *4.1. Approximations to the non-linear model*

The objective function of the NLP model is strongly nonlinear. Not only Eq. (8) has a factor composed by a logarithmic function but also has a product of this logarithmic function, an integer variable ($a_{uc}$), and the inverse of an integer variable ($1/a_{uc}$). Thus, we propose some strategies to devise linear and quadratic programming formulations to approximate the NLP model.

### *4.1.1. Linear approximations*

To linearize the objective function, firstly, we introduce a continuous non-negative variable $bw_c$ to represent the bandwidth assigned to each UE that is connected to cell $c \in \mathcal{C}$. Then, the division $\frac{BW_c}{\sum_{u \in U} a_{uc}}$ from Eq. (8) can be replaced by this variable. To define this variable the following constraint can be added:

$$\sum_{u \in \mathcal{U}} bw_c a_{uc} \leq BW^c s_c \tag{13}$$

which determines that the sum of bandwidth assigned to UEs connected to a cell is not larger than the total bandwidth of that cell $BW^c$ as long as this cell is activated ($s_c = 1$). Then, in the objective function and in the new restriction (13) there is still the bilinear term $bw_c a_{uc}$. To represent this product we used the transformation proposed by Glover & Woosley (1974) adding an auxiliary continuous variable $z_{uc}$. Then, restrictions (15)-(17) are added to express the linearization of the product of variables $bw_c$ and $a_{uc}$:

$$z_{uc} \leq BW^c a_{uc}, \qquad \forall u \in \mathcal{U}, c \in \mathcal{C} \tag{14}$$

$$z_{uc} \leq bw_c, \qquad \forall u \in \mathcal{U}, c \in \mathcal{C} \tag{15}$$

$$z_{uc} \geq bw_c - (1 - a_{uc})BW^c, \qquad \forall u \in \mathcal{U}, c \in \mathcal{C} \tag{16}$$

There is still the logarithmic function in Eq. (8). To convert Eq. (8) into a linear expression, we drop this logarithmic part. With this transformation, the linear objective function can be written as:

$$Max \sum_{\substack{u \in \mathcal{U} \\ c \in \mathcal{C}}} z_{uc} \tag{17}$$

However, since the objective function does not include variable $SINR$ anymore and in order to consider the maximization of the $SINR$ as a relevant feature of the QoS provided to the UEs, we force that each UE is connected to the active cell that provides the highest $SINR$ by introducing Eqs. (18) and (19). Connecting the UEs to the cell that provides the highest $SINR$ is a common strategy in CSO (Luna et al., 2018, 2020).

$$SINR_u^{max} \geq \frac{Pr_{uc} s_c}{\sum_{c' \in \mathcal{C}(c)} Pr_{uc'} \, s_{c'} + Pn_c}, \qquad \forall \, u \in \mathcal{U}, c \in \mathcal{C} \tag{18}$$

$$SINR_u^{max} \leq \frac{Pr_{uc} s_c}{\sum_{c' \in \mathcal{C}(c)} Pr_{uc'} \, s_{c'} + Pn_c} + (1 - a_{uc})BigM_u, \qquad \forall \, u \in \mathcal{U}, c \in \mathcal{C} \tag{19}$$

Where $BigM_u$ is a sufficiently large positive constant that makes Eq. (19) redundant when the UE is not assigned to that cell ($a_{uc} = 0$). The more information about the instance that is addressed, the better $BigM_u$ can be estimated. In this preliminary work, we assumed that no data is available beforehand, and we set $BigM_u$ to the maximum value achievable by the first term of the right-hand side of Eq. (9), i.e., $BigM_u = \max\limits_{c \in C} \left\{ \frac{Prx_{uc}}{Pn_c} \right\}$. However, Eqs. (18) and (19) are not linear due to the presence of an inverted variable ${}^{1}/_{a_{uc}}$. The linearization of Eqs. (18) and (19) was handled in two different ways, giving place to two different linear approximation models: Direct Linear Programming (DLP) model and Inverted Linear Programming (ILP) model.

#### *4.1.1.1. Direct Linear Programming (DLP) model*

The first way to linearize Eqs. (18) and (19) is to take advantage that the denominator $\sum_{c' \in \mathcal{C}(c)} Prx_{uc'} \, s_{c'} + Pn_c$ is always a positive expression since at least the noise power (Eq. (6)) will be positive. Considering this, Eqs. (18) and (19) can be algebraically transformed into the following Eq. (20) and (21) respectively. A detailed explanation of the algebraic transformation is provided in Appendix B.

$$\sum_{c' \in \mathcal{C}(c)} \left( Prx_{uc'} y_{uc'} - BigM_u Pr_{uc'} s_{c'} + BigM_u Pr_{uc'} h_{ucc'} \right) + SINR_u Pn_c a_{uc} BigM_u Pn_c - BigM_u Pn_c - Pr_{uc} s_c \leq 0, \qquad \forall\, u \in \mathcal{U}, c \in \mathcal{C} \tag{20}$$

$$\sum_{c' \in \mathcal{C}(c)} Pr_{uc'} y_{uc'} + SINR_u Pn_c - Pr_{uc} s_c \geq 0, \qquad \forall\, u \in \mathcal{U}, c \in \mathcal{C} \tag{21}$$

Once again, the methodology proposed by Glover and Woosley (1974) is used to replace the product of variables $SINR_u$ and $s_c$ with variable $y_{uc}$ and the product of variables $s_{c'}$ and $a_{uc}$ with variable $h_{ucc'}$ (cell $c$ is different from cell $c'$) and linearize Eqs. (20) and (21). For this linearization, the following constraints are added to the model:

$$y_{uc} \leq BigM^u s_c, \qquad \forall u \in \mathcal{U}, c \in C \tag{22}$$

$$y_{uc} \leq SINR_u, \qquad \forall u \in \mathcal{U}, c \in C \tag{23}$$

$$y_{uc} \geq SINR_u - (1 - s_c) BigM^u, \qquad \forall u \in \mathcal{U}, c \in \mathcal{C} \tag{24}$$

$$h_{ucc'} \leq a_{uc}, \qquad \forall u \in \mathcal{U}, c, c' \in \mathcal{C} \tag{25}$$

$$h_{ucc'} \leq s_c, \qquad \forall u \in \mathcal{U}, c, c' \in \mathcal{C} \tag{26}$$

$$h_{ucc'} \geq a_{uc} + s_{c'} - 1, \qquad \forall u \in \mathcal{U}, c, c' \in \mathcal{C} \tag{27}$$

Thus, the first linear model it is called the “Direct” Linear Programming (DLP) model and is composed by Eqs. (13)-(17) and (20)-(27) (Eqs. (20) and (21) with the inclusion of the replacement of the bilinear terms with $y_{uc}$ and $h_{ucc'}$).

#### *4.1.1.2. Inverted Linear Programming (ILP) model*

The second form to linearize Eqs. (18) and (19) is to invert the formula of $SINR$ and instead of searching for the maximum $SINR$, search for the minimum of the inverted $SINR$ ($invSINR$). Thus, Eq. (18) and (19) can be replaced by Eqs. (28) and (29).

$$invSINR_u^{min} \leq \frac{\sum_{c' \in \mathcal{C}(c)} Pr_{uc'} s_{c'} + Pn_c}{Prx_{uc}} + (1 - s_c) BigM', \qquad \forall\, u \in \mathcal{U}, c \in \mathcal{C} \tag{28}$$

$$invSINR_u^{min} \geq \frac{\sum_{c' \in \mathcal{C}(c)} Pr_{uc'} s_{c'} + Pn_c}{Pr_{uc}} + (a_{uc} - 1) BigM'', \qquad \forall\, u \in \mathcal{U}, c \in \mathcal{C} \tag{29}$$

The parameters $BigM'$ and $BigM''$ are a sufficiently large positive constant that make Eq. (28) and (29) redundant when the cell $c$ is not activated ($s_c = 0$) or the UE $u$ is not connected to cell $c$, respectively. Both constants can take the maximum value achievable by the first term of the right-hand side of the equation, i.e., $BigM' = BigM'' = \frac{\sum_{c' \in \mathcal{C}(c)} Prx_{uc'} + Pn_c}{Prx_{uc}}$. Thus, the second linear model is composed by Eqs. (13) -(17) and (28) -(29) and, hereafter, it is called the “Inverted” Linear Programming (ILP) model. A detailed explanation of the algebraic transformation is provided in Appendix B.

#### *4.1.2. Quadratic approximations*

As aforementioned, in the linear approximations the $SINR_u$ is not considered in the objective function (Eq. (14)). To include the $SINR_u$, a quadratic model is proposed in which the term $log_2(1 + SINR_u)$ of the capacity formula is approximated with using the first two terms of a Taylor series. Thus, the Taylor series approximation of the capacity around point $\alpha$ is:

$$log_2(1 + \alpha) + \frac{1}{1 + SINR_u}(SINR_u - \alpha)$$

Considering that the variable $SINR_u$ can adopt values between 0 and $BigM_u \left(= \max_{c \in C}\left\{\frac{Prx_{uc}}{Pn_c}\right\}\right)$, we picked as the $\alpha$ point the intermediate value $\frac{BigM_u}{2}$. Thus, the quadratic approximation model is:

$$
\begin{aligned}
Max \sum_{\substack{u \in \mathcal{U} \\ c \in \mathcal{C}}} \Bigg( & z_{uc} log_2 \left(1 + \frac{BigM_u}{2}\right) \frac{BigM_u}{2 + BigM_u} \\
& - z_{uc} SINR_u log_2 \left(1 + \frac{BigM_u}{2}\right) \frac{BigM_u}{2 + BigM_u} \Bigg)
\end{aligned}
\tag{30}
$$

In the quadratic model, the restrictions about connected each UE to the cell which provides the maximum $SINR_u$ are not strictly necessary since the $SINR_u$ is already included in the objective function. Adding these constraints would act as a reinforcement. On the one hand, as aforementioned connecting UE with the cell that provides the maximum *SINR* is a normal strategy in related works. On the other hand, the impact of the number of constraints on the complexity of the model can be analyzed. In NP-hard problems -as the one presented in this paper-, if the problem is weakly constrained, a complete algorithm will easily find a solution. Also, if the problem is very strongly constrained, the problem becomes easy to solve since the complete algorithm can prune most of the branches in the search tree (Yokoo et al., 1997). Therefore, the most difficult problems will exist in an intermediate scenario between the two extremes of weakly and strongly constraints problems, i.e., the phase transition region (Cheeseman et al., 1991). Thus, adding the equations to force the model to connect each UE to the cell that provides the maximum $SINR$ may have a trade-off effect in the computational cost of the optimization process. Moreover, it had been recognized that this strategy may not be always the best choice (Andrews et al., 2014).

Then, we construct two quadratic models. The “Simple” Quadratic Programming (SQP) model which comprehends Eqs (9)-(11), (13), (15)-(17), and (30); and the “MaxSINR” Quadratic Programming (MQP) model which comprehends Eqs (10)-(11), (13), (15)-(17), (30), and (20)-(27). Recall that the nomenclature and the algebraic transformations are included on Appendixes A and B, respectively.

### *4.2. A prototype multiobjective evolutionary algorithm with local search for the bi-objective CSO problem*

The bi-objective CSO problem proposed in Luna et al. (2018) aims at maximizing the capacity provided to the users while also minimizing the energy consumed by the active cells. In this regard, the capacity provided to the users is computed by Eq. (1) and the power consumed ($PC$) is computed as the sum of power consumed by each cell ($PW_c$) as in Eq. (31).

$$\min PC = \sum_{c \in \mathcal{C}} PW_c \, s_c \;\; with \;\; PW = \alpha \, P + \beta + \delta \, S + \rho \tag{31}$$

where $P$ denotes the transmitted power, the coefficient $\alpha$ is the efficiency of transmit, $\beta$ is the power dissipated due to signal processing and site cooling, $\delta$ is the dynamic power consumption per unit data, $S$ is the actual traffic demand served by the cell, and $\rho$ is the power consumption of the transmitting device.

As aforementioned, a complementary goal of this work is to propose a local search operator based on the approximated mathematical programming models developed to address the CSO problem, to be incorporated into the Multiobjective Evolutionary Optimization Algorithm (MOEA) developed by Luna et al. (2018). According to the classification of strategies for introducing local search in metaheuristics proposed by Duan et al. (2013), this work uses the Every Solution with Probability (ESP) strategy, where the local search procedure is applied to each obtained solution with a certain probability. This approach has been shown to provide an effective balance between exploration and exploitation, improving the robustness of the search while maintaining computational efficiency. The probabilistic application of local search prevents excessive computational overhead while ensuring that promising solutions receive refinement, ultimately leading to improved optimization performance. Moreover, integrating a mathematical programming-based operator into a population-based metaheuristic, such as evolutionary algorithms, has been extensively recognized as a valid strategy for metaheuristic hybridization (Talbi et al., 2016). The resulting algorithms, referred to as matheuristics, leverage the strengths of both paradigms to improve solution quality and convergence properties.

The local search operator is introduced as shown in Algorithm 1. The MOEA+LS is based on the well-known NSGA-II with the additional inclusion of the local search after each offspring generated by crossover and mutation. The operator is applied to a solution with a probability $p^{LS}$ (line 8). If local search is applied, firstly, a subproblem is selected (line 10). The subproblem is a small region of the UDN, which is selected based on the parameter $area^{LS}$. Once this area is determined, only the cells and UEs inside it are considered for the subproblem, keeping the remaining part of the UDN as a constant. Then, the approximated mathematical programming model is built and solved by a solver. If a solution is obtained within the time limit given to the solver ($tl^{LS}$), the `LocalSearch` subprocedure returns a solution $s'$ of the subproblem (lines 24-25) which is inserted in global solution $S$ and replace in the offspring population (lines 13-14). If the `LocalSearch` does not find a feasible solution to the subproblem (lines 26-27), no change is performed to the global solution $S$.

Algorithm 1 MOEA with Local Search (MOEA+LS).

```
0: procedure MOEA+LS($p^{LS}$, $tl^{LS}$, $area^{LS}$)
1: t ← 0
2: initialize($P(0)$)
3: while not stoppingCriterion do:
4:  evaluate($P(t)$)
5:  parents ← selection($P(t)$)
6:  offspring ← evolutionaryOperators($P(t)$)
7:  $r$ ← rand()
8:  if $r \leq p^{LS}$ then
9:       for $s$ in offspring do
10:           $s_{\varepsilon} \leq PickSubproblem(s, area^{LS})$
11:           $s'$ ← LocalSearch($Neighborhood(s_{\varepsilon}), tl^{LS}$)
12:           if $s' \neq s_{\varepsilon}$ then
13:                $s \leftarrow s'$
14:                Update(offspring, $s$)
15: $P(t+1)$ ← replacement(offspring, $P(t)$)
16: $t = t + 1$
17: end while
18: end procedure
19:
20: subprocedure LocalSearch($Neighborhood(s_{\varepsilon}), tl^{LS}$)
21: $\mathcal{C}$ ← $GetCells(Neighborhood(s_{\varepsilon}))$
22: $\mathcal{U}$ ← $GetUEs(Neighborhood(s_{\varepsilon}))$
23: $m$ ← Build model $ILP$ considering $\mathcal{C}$ and $\mathcal{U}$
24: if Solve $m$ gets a feasible solution $s'$ in $tl^{LS}$ then
25:      return $s'$
26: else:
27:      return $s_{\varepsilon}$
28: end subprocedure
```

# 5. Results and discussion

This section is devoted to presenting the computational experimentation conducted on the linear and quadratic approximation models and the preliminary evaluation of the matheuristic. It starts with the implementation details, and then, with the description of the instances and the analysis of the results reached.

## *5.1. Implementation details and resolution platform*

To evaluate the efficiency of linear and quadratic approximations for the CSO problem, we have conducted tests on a set of realistic instances. The experimentation uses various computational tools implemented in Java. The linear models, encompassing both DLP and ILP formulations, have been tackled using Gurobi Optimizer 10.0 (Gurobi Optimization, 2022) and CPLEX 20.1.1 (International Business Machines Corporation, 2022). Similarly, the quadratic models, involving both SQP and MQP formulations, have been solved using Gurobi and CPLEX, leveraging their support for non-convex quadratic programming problems in their Java implementations. Additionally, the purely non-linear solver SCIP Optimization Suite 8.0 (Bestuzheva et al., 2021) is employed, with the resolution facilitated by the JSCIPOpt project[1]. FICO Xpress Optimizer 8.13.3 (FICO, 2022) has also undergone preliminary testing but has been excluded from the final results due to its suboptimal performance—achieving feasible solutions in only 1 out of 17 instances for the DLP model and none for the ILP, SQP, or MQP models. Furthermore, FICO lacks support for non-convex quadratic programming problems. For comparative purposes, SCIP is also used to solve the NLP model. Since the JSCIPOpt project does not support non-linear problems beyond quadratic ones, resolving the NLP with SCIP was executed using the Python API (PySCIPOpt[2]).

The values of $Pr$, $Pn$, and, thus, $SINR$ can be very low and, as a consequence, the solvers can experience numerical issues. Gurobi and CPLEX have specific options for enhancing the numeric floating precision. Activating this element has been enough for Gurobi. However, CPLEX still indicated numerical instability. For example, in Eq. (20) the term $BigM_u Pr x_{uc'} h_{ucc'}$ was, on some occasions, ignored by the solver, i.e., considered to be equal to zero. To address numerical issues stemming from very small coefficients, scaling is a common technique used in optimization problems. Scaling is typically preferred over other techniques, such as modifying the solver’s algorithmic parameters, because it directly addresses the root cause of the issue from the input data (Gurobi Optimization, 2022; International Business Machines Corporation, 2022; Klotz & Newman, 2013; Klotz, 2014). In our case, scaling $Pn$ and $Prx$ does not affect the outcome of the model, provided both are scaled by the same factor. This is based on the formula for $SINR$ (Eq. (9)), where both the numerator and denominator can be multiplied by a constant without changing the result. All equations involving $Pn$ and $Prx$ are derived from this formula. Thus, a scaling of the terms $Pr$ and $Pn$ has been performed according to the following procedure in Algorithm 2, in which $feasTol$ is the feasibility tolerance of the solver. In the three solvers the default tolerance is $10^{-6}$. The constant $f$ is set to 1.

[1] https://github.com/scipopt/JSCIPOpt
[2] https://github.com/scipopt/PySCIPOpt

Algorithm 2 Scaling of $Pn$ and $Pr$.

```
procedure Scaling($Pn$, $Pr$, $feasTol$, $f$)
initialize $dist \leftarrow 0$
for all $c \in \mathcal{C}$ do
  if $Pn_c - feasTol \leq dist$ then
        $dist \leftarrow Pn_c - feasTol$
  for all $u \in \mathcal{U}$ do
        if $Pr_{uc} - feasTol \leq dist$ then
        $dist \leftarrow Pr_{uc} - feasTol$
  if $dist \leq 0$ then
        $scaleFactor \leftarrow 10^{f[-log_{10}(-dist)]}$
        for all $c \in \mathcal{C}$ do
              $Pn_c \leftarrow Pn_c \times scaleFactor$
              for all $u \in \mathcal{U}$ do
                    $Prx_{uc} \leftarrow Pr_{uc} \times scaleFactor$
EndProcedure
```

The execution platform for the computational experimentation was a personal computer with a Linux operative system processor Intel(R) Core(TM) i7-4790 CPU @ 3.60GHz and 32 GB of RAM memory. The time limit was set to 3600 seconds except for the NLP solved by SCIP which was given three hours to be used for validation purposes.

## *5.2. Description of instances*

During the computational experimentation phase, the realistic instances used are those introduced in Luna et al. (2018), which include heterogeneous scenarios where cells are deployed based on an independent Poisson Point Process (PPP) characterized by a parameter $\lambda_c$, that account for the density of deployed BSs. This deployment encompasses various types of cells, namely femtocells, picocells, microcells, and macrocells, each increasing in size. UEs are also positioned using a PPP defined by $\lambda_u$, the density of UEs, utilizing the social attractors (SAs) model introduced by Mirahsan et al. (2015). This deployment model integrates two factors, $\alpha$ and $\beta$, which determine the strength of attraction between cells and SAs, as well as between SAs and UEs, respectively. These factors have been configured as $\alpha = \beta = 0.25$. Among the model instances employed in Luna et al. (2018), only those involving a low deployment density for both cells and UEs (LL) have been selected for this study with exact approaches. For UEs, this corresponds to a value of $\lambda_u = 1000$. Regarding the distinct types of cells, Table 1 provides the $\lambda_c$, along with the transmission gain ($G_{tx}$) and the operating frequency of the antenna ($f$) of each type of cell.

Table 1. Description of the different types of cells used for constructing the instances.

| Type of cell | $\boldsymbol{G_{tx}}$ | $\boldsymbol{f}$ | $\boldsymbol{\lambda_c}$ |
| --- | --- | --- | --- |
| **macro** | 14 | 2 GHz ($BW^c = 100\ MHz$) | - |
| **micro1** | 12 | 3.5 GHz ($BW^c = 175\ MHz$) | 100 |
| **micro2** | 10 | 5 GHz ($BW^c = 250\ MHz$) | 100 |
| **pico1** | 5 | 10 GHz ($BW^c = 500\ MHz$) | 500 |
| **pico2** | 7 | 14 GHz ($BW^c = 700\ MHz$) | 500 |
| **femto1** | 4 | 28 GHz ($BW^c = 1400\ MHz$) | 1000 |
| **femto2** | 3 | 66 GHz ($BW^c = 3300\ MHz$) | 1000 |

## *5.3. Numeric results of approximated mathematical programming models*

The main numeric results of the 17 instances considered are shown in Table 2, which includes the capacity obtained by each of the proposed combination of solver (Gurobi, CPLEX, and SCIP) and model (ILP, DLP, MQP, SQP, and NLP) expressed as the relative distance computed by Eq. (32).

$$dist^{sol-model} = \frac{Best\ capacity - Capacity^{sol-model}}{Best\ capacity}\% \tag{32}$$

where $Best\ capacity$ represent the best (largest) capacity value obtained for each instance by any of the proposed models, and $Capacity^{sol-model}$ represents the capacity value obtained for a specific combination of solver and model. At the bottom, the Table also reports the average of the distances computed by Eq. (32), the number of instances in which a solution is obtained and the average computing time of the runs.

Table 2. Description of results of approximated mathematical formulations using different solvers.

| Instance | **SCIP-SQP** | **SCIP-MQP** | **CPLEX-DLP** | **CPLEX-ILP** | **CPLEX-SQP** | **CPLEX-MQP** | **Gurobi-DLP** | **Gurobi-ILP** | **Gurobi-SQP** | **Gurobi-MQP** | **SCIP-NLP** |
|---|---|---|---|---|---|---|---|---|---|---|---|
| 15X15-1 | 77.56% | 97.17% | 76.17% | 84.21% | 89.60% | - | 78.02% | 95.24% | 85.59% | **0.00%** | 96.89% |
| 15X15-2 | 84.37% | 92.22% | 82.35% | 69.58% | 80.38% | - | 85.98% | **0.00%** | 82.03% | 59.27% | - |
| 15X15-3 | 0.82% | 8.31% | 20.59% | 22.14% | 2.69% | - | 8.31% | 42.48% | **0.00%** | 8.31% | 99.86% |
| 15X15-4 | 96.14% | - | 94.08% | 96.60% | - | - | 94.08% | 62.48% | **0.00%** | 94.08% | - |
| 15X15-5 | 0.62% | 97.69% | 98.53% | 98.52% | 0.62% | - | 98.13% | 100.00% | **0.00%** | 99.75% | 16.49% |
| 15X15-6 | 97.78% | 98.11% | 98.63% | 96.39% | - | - | 95.53% | 97.63% | **0.00%** | 98.86% | 99.52% |
| 16X16-1 | 66.30% | 97.54% | 78.10% | 97.68% | - | - | 97.57% | 53.05% | **0.00%** | 42.11% | 92.03% |
| 16X16-2 | **0.00%** | 90.49% | 90.69% | 81.48% | 0.40% | 90.49% | 90.69% | 90.49% | **0.00%** | 90.49% | 99.64% |
| 16X16-3 | 74.71% | 96.91% | 66.88% | 0.00% | 67.47% | - | 58.39% | 74.54% | 13.02% | 59.64% | 98.43% |
| 16X16-4 | 79.03% | - | 74.28% | 60.84% | 55.88% | - | 65.68% | 56.40% | **0.00%** | 62.70% | 95.43% |
| 16X16-5 | 98.23% | 98.65% | 96.17% | 94.61% | 64.26% | **0.00%** | 97.04% | 94.29% | 97.67% | 97.02% | 99.97% |
| 16X16-6 | **0.00%** | 9.77% | 57.57% | 55.19% | 59.93% | - | 55.14% | 55.19% | **0.00%** | 9.77% | 55.47% |
| 20X20-1 | 99.76% | - | 99.18% | 87.20% | - | - | 95.98% | 95.50% | **0.00%** | 92.35% | - |
| 20X20-2 | 80.68% | 100.00% | 55.19% | 65.13% | - | - | 68.80% | 73.62% | 22.40% | **0.00%** | - |
| 20X20-3 | 0.35% | 93.48% | 82.50% | 98.07% | - | - | 76.27% | 99.63% | **0.00%** | 75.31% | - |
| 20X20-4 | **0.00%** | 100.00% | 43.13% | 76.73% | - | - | 43.13% | 39.24% | 46.19% | 34.73% | - |
| 20X20-5 | 97.55% | 99.85% | 99.99% | 89.09% | 92.97% | - | 84.83% | 92.03% | **0.00%** | 86.39% | - |
| Average distance | 56.11% | 84.30% | 77.30% | 74.91% | 51.42% | 45.25% | 76.09% | 71.87% | 20.41% | 59.46% | 85.37% |
| n° of instances with no solution | 0 | 2 | 0 | 0 | 7 | 15 | 0 | 0 | 0 | 0 | 7 |
| Avg. computing time (sec) | 3256 | 2576 | 14 | 2 | 2555 | 2156 | 81 | 1089 | 1328 | 238 | 9191 |

The main results can be described as follows:

***Feasibility***. Many solver-model combinations encountered challenges in achieving feasible solutions across various instances. For instance, in 15 out of 17 instances, CPLEX-MQP reached the time-out limit without obtaining a solution. Additionally, CPLEX faced difficulties in achieving feasibility for the SQP model in 7 out of 17 instances, the same number of instances than the relatively more complex NLP with SCIP. Finally, SCIP-MQP was not able to obtain a feasible solution in two instances. In contrast, Gurobi consistently reached feasible solutions for all models and instances. The same occurred with SCIP when used for the SQP model and CPLEX when applied to the linear models ILP and DLP.

***Quality of the solutions***. Regarding the quality of the solutions, Gurobi-SQP emerged as the top performer, achieving the best solution in 11 out of 17 instances. SCIP-SQP secured the best solution in three out of 17 instances, and Gurobi-MQP led in two out of 17 instances. Notably, CPLEX-MQP attained the best solution in one of the two instances it was able to solve. In terms of average performance, Gurobi-SQP delivered the best results, achieving an average distance to the best solution of 20.41%. CPLEX-MQP and CPLEX-SQP followed with average distances to the best solution of 45.25% and 51.42%, respectively. However, it is important to note that these averages were calculated based on a very limited number of instances. When comparing the different formulations, the ILP model achieved slightly better results than the DLP in the linear formulations, showing an average improvement of 3.31% across all successfully solved instances and solvers—4.22% with CPLEX and 2.39% with Gurobi. For the quadratic models, the SQP formulation outperformed the MQP, achieving an average improvement of 20.24%. Specifically, SQP showed a 28.19% improvement over MQP with SCIP and a 39.01% improvement with Gurobi. However, with CPLEX, the relation was reversed, and MQP performed better on average by 6.17%. This result, however, was influenced by the large number of instances that CPLEX and MQP were unable to solve.

***Computing times***. On average, the quadratic models proved to be more time-consuming, indicating their relative complexity. Among the quadratic models, those solved by SCIP, especially SCIP-SQP, demanded the largest time. Gurobi consistently delivered relatively better results across all categories. However, for linear models, it is worth mentioning that Gurobi exhibited longer average computing times compared to CPLEX. The NLP model was excluded from this assessment since, as previously mentioned, it was allocated more computing time for the purpose of comparison.

***Overall Model assessment***. When addressing quadratic models, Gurobi stands out in terms of both solution quality and computing times compared to SCIP and CPLEX. The strategy of adding constraints regarding the connection between the user and the cell that provides the maximum $SINR$ to reduce the search space in quadratic models did not prove efficient since, for each solver, MQP generally required more computing time and obtained worse results. However, if longer computing times are not feasible or advisable, linear models offer a robust alternative. Among these linear models, CPLEX appears to be relatively more efficient than Gurobi, particularly in terms of computing times, while maintaining a relatively similar solution quality. When solved with Gurobi, ILP model achieved slightly better average results but at a significantly longer computing time. Conversely, when solved with CPLEX, ILP model also performed slightly better and showcased significantly improved computing times, averaging just 2 seconds. The aforementioned relatively complexity of the NLP model seems to be corroborated, as SCIP struggled to find suitable solutions even with extended time limits.

In conclusion, the choice of solver and model should be made in consideration of the specific optimization requirements, available computational resources, and the nature of the problem being addressed. Gurobi is a strong candidate for quadratic models, while CPLEX may be preferred for linear models with efficiency constraints. Additionally, the inherent complexity of the NLP model should be taken into account when planning optimization strategies.

### *5.4. Preliminary experimentation of a bi-objective matheuristic*

In this section, we present preliminary results using the previously developed ILP model, solved by Gurobi, as a local search operator in the hybrid MOEA introduced by Luna et al. (2020). This preliminary computational experimentation involves four instances on a 100x100 grid. The choice of the ILP model and Gurobi as a solver has been made after analyzing the results of the previous Section, identifying this combination as a compromise between the quality of the solutions and reduced computing time, essential for maintaining the global performance of the MOEA. This preliminary experimentation uses the proposed metaheuristics with the same crossover and mutation probabilities as determined in Luna et al. (2020), i.e., 0.9 and ${}^{1}/_{active\ cells}$, respectively. The population size is set to 100, with a maximum of 5000 function evaluations. Each instance is tackled both with and without the local search operator. Hereafter, the term MOEA is used when the metaheuristic of Luna et al. (2020) is applied, and MOEA+LS is used when the local search operator is included. In MOEA+LS, the local search is applied with a 0.05 probability after generating the offspring with the evolutionary operators. The ILP model is applied in a random 10x10 grid area (each gridpoint represents $5m^2$) with a time limit of 20 seconds for Gurobi to return a partial solution, which if feasible, it is inserted into the global solution by setting the resulting the newly reached cell state (activated/deactivated) computed by the LS within in the optimized area; otherwise, no change is made. The UE to cell assignment is performed after the replacement of the local subproblem in the solution using the rule of the maximum-SINR criteria as it is performed in the original MOEA (Luna et al., 2020).

Table 3 reports the results of the relative hypervolume (RHV) reached by the approximated Pareto fronts, a widely known quality indicator used in the multi-objective domain. RHV is a Pareto-compliant indicator that computes the volume enclosed by the non-dominated solutions of an approximated Pareto front, and measures both convergence towards the Pareto front and diversity of the non-dominated solutions along this approximated front. The larger the HV value, the better.

Table 3. Relative hypervolume results of preliminary computational experimentation of prototype MOEA with local search.

| | | **MOEA** | | | | **MOEA+LS** | | | |
|---|---|---|---|---|---|---|---|---|---|
| **Instance** | Test | Mean/ Median | std dev./ iqr | Min | Max | Mean/ Median | std dev./ iqr | Min | Max |
| **100x100-1** | K-W | 0.4444 | 0.0630 | 0.3707 | 0.5798 | **0.6307** | 0.0608 | 0.5246 | 0.8645 |
| **100x100-2** | ANOVA | 0.4833 | 0.0289 | 0.4072 | 0.5546 | **0.7550** | 0.0432 | 0.6785 | 0.8898 |
| **100x100-3** | ANOVA | 0.4354 | 0.0368 | 0.3716 | 0.5064 | **0.8079** | 0.0384 | 0.7245 | 0.9046 |
| **100x100-4** | K-W | 0.3637 | 0.0434 | 0.2962 | 0.4394 | **0.6442** | 0.1023 | 0.5610 | 0.8654 |
| **Average** | - | 0.4327 | - | 0.3614 | 0.5205 | **0.7094** | - | **0.6222** | **0.8811** |

As the algorithms are stochastic, a total of 30 independent runs are carried out with each metaheuristic for each instance and, in order to provide the results with statistical confidence (Nesmachnow et al., 2021), the following procedure has been undertaken: First, a normality test using the Shapiro–Wilk test is performed. If the sample has a normal distribution, the analysis of variance (ANOVA) test is applied to examine significant differences among means, and the standard deviation (std dev) is reported as a dispersion metric. Conversely, if at least one of the metaheuristics does not follow a normal distribution, the Kruskal-Wallis test is employed to identify significant differences among medians, and the interquartile range (iqr) is reported as a dispersion metric (Rossit et al., 2022). All the tests have a confidence level of 95% ($p-value < 0.05$).

Table 3 includes, from left to right, the comparison test that is applied (in which K-W stands for Kruskal-Wallis test), the mean/median value, the dispersion metric, and the minimum and maximum value obtained for each instance. Values in bold represent the best outcomes for each metric. All the results shown have significant differences among means/medians identified by the statistical test, so no special marks have been used to highlight this fact.

Table 3 underscores that the approximated fronts reached by MOEA+LS consistently reach a higher (better) RHV value compared to that of the standard MOEA in all instances. On average, the MOEA+LS obtained 27.77% larger values of RHV than the standard MOEA. Moreover, the maximum value achieved for the RHV by MOEA+LS for all the instances was 36.10% larger than for the standard MOEA. To further analyze these results, Figure 2 displays a representative approximated front computed by the two algorithms. The matheuristic (MOEA+LS) is clearly able to explore the region of the search space with solutions of lower power consumption, which is a particularly interesting point as the LS is devised to improve the capacity objective. This is justified because switching off cells not only reduces the energy consumption, but also reduces interferences, thus increasing the SINR and, hence, the capacity provided to UEs. This scenario is particularly relevant during periods of low traffic demand, where the optimization focus shifts towards maintaining quality service with minimal active cells.

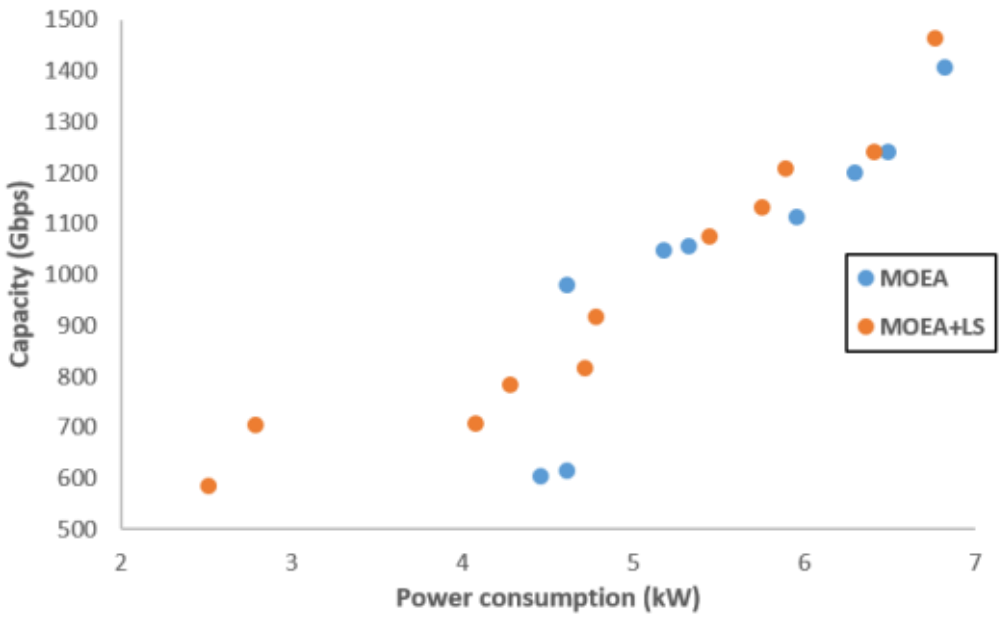

(a) Instance 100x100-1

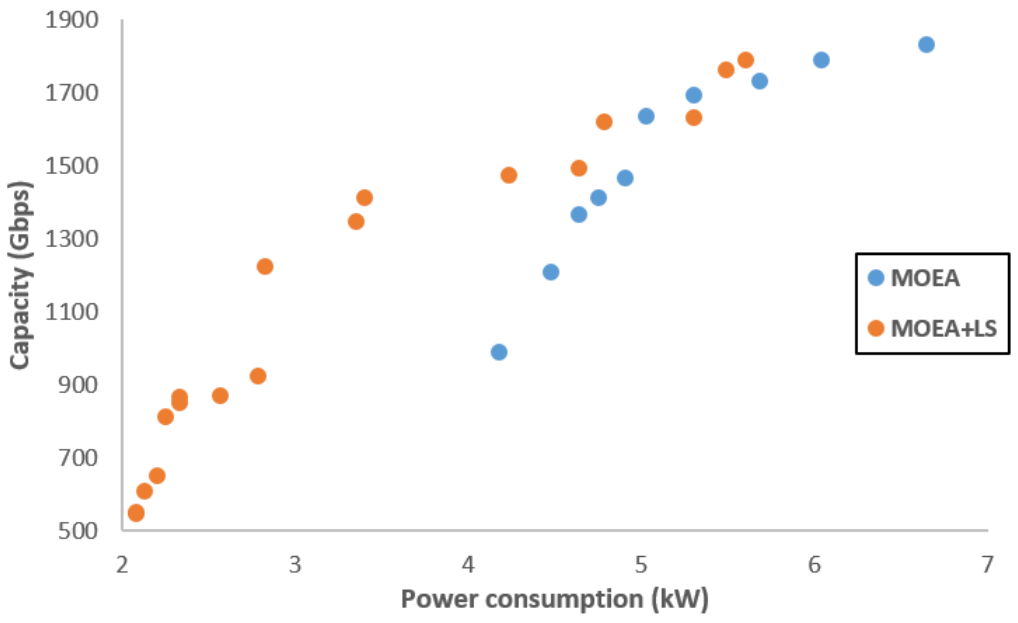

(b) Instance 100x100-2

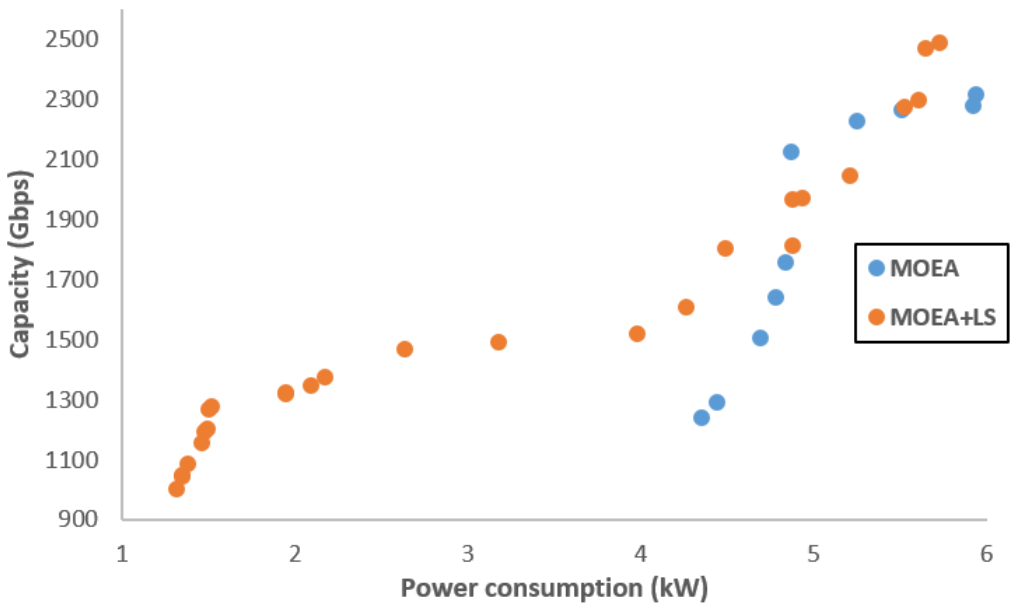

(c) Instance 100x100-3

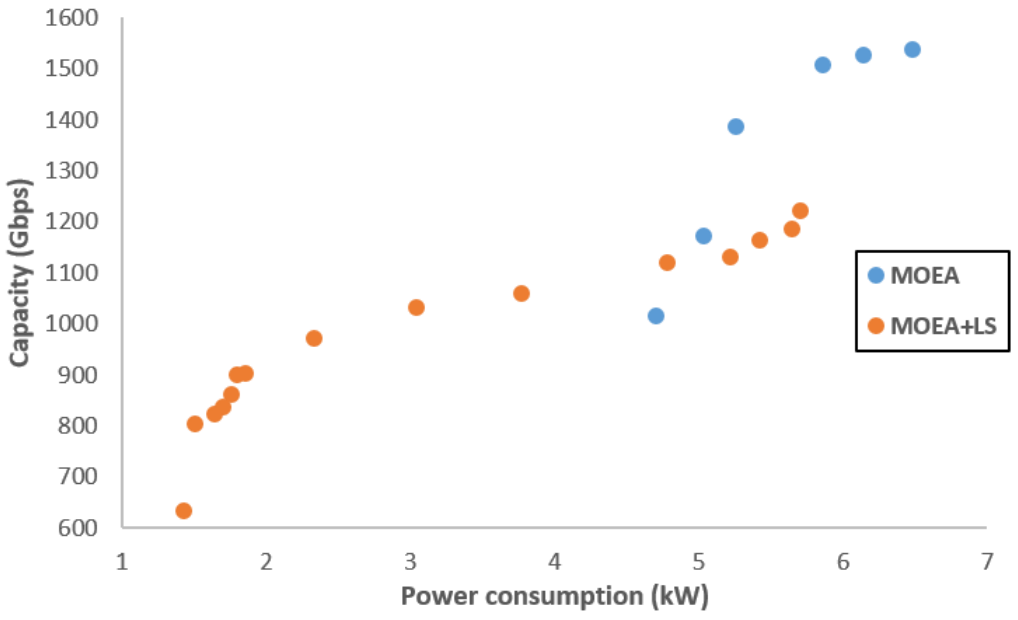

(d) Instance 100x100-4

Figure 2. Pareto Fronts obtained by the preliminary experimentation with the prototype MOEA+LS and MOEA.

This preliminary experimentation with the MOEA+LS establishes a robust foundation for conducting a larger-scale experiment, providing valuable insights into its performance. In the subsequent phases, various features can be fine-tuned within this matheuristic to further optimize its performance. Key features to be considered for adjustment include:

***Probability of local search application***. The probability of applying the local search operator within the metaheuristic can be adjusted to find the optimal balance between exploration and exploitation. Fine-tuning this parameter may enhance the algorithm's adaptability to different problem instances.

***Size of the optimized area in local search***. Modifying the size of the optimized area in the local search can impact the algorithm's granularity in exploring the search space. Experimenting with different sizes may reveal an optimal range for improved performance.

***Time limit for the solver***. Adjusting the time limit for the solver in the local search allows for a trade-off between the quality of the obtained solution and computational efficiency. Optimizing this parameter is crucial for achieving a balance between solution quality and runtime.

***Using other approximated models for local search***. Other proposed approximated models, such as the “simple” quadratic model (SQP) model solved by Gurobi, which also have a good relation between capacity enhancer and computing time required for providing a feasible solution can be tested as alternative local search operators. Comparing the performance of different models can provide insights into the effectiveness of each in enhancing the MOEA.

By systematically adjusting and optimizing these features, the extended experimentation can contribute to refining the MOEA+LS and better characterizing the impact of LS in the exploration of the search space, making it more adaptable and effective across a broader range of scenarios.

## 6. Conclusions

The Cell Switch-Off problem has emerged as an important optimization challenge in the dynamic landscape of 5G/B5G/6G technologies because of the stringent sustainability requirements of these systems. Given the inherent complexity of its direct mathematical formulation, characterized by nonlinearity, solving this problem becomes a sophisticated task. This study takes a focused approach, extensively exploring linear and quadratic approximations to the intricate CSO model. The objective is to establish efficient resolution methods capable of delivering robust solutions within practical time constraints.

To achieve this, diverse mathematical formulations were conceptualized and systematically compared under realistic scenarios. The study goes further to evaluate the effectiveness of state-of-the-art solvers in addressing the CSO problem. The culmination of these efforts is reflected in a prototype assessment, wherein the most promising combination of formulation and solver functions as a local search operator within a Multi-Objective Evolutionary Algorithm (MOEA). The results showed that among the linear models, the ILP formulation obtained results that are on average 3.31% better than the DLP. Regarding the quadratic formulations, the SQP obtained results that are on average 20.24% better than the MQP formulation. As to the solvers, Gurobi is a strong candidate for quadratic models, while CPLEX may be preferred for linear models with efficiency constraints. Additionally, the inherent complexity of the NLP model was proved in comparison to the approximated models and should be taken into account when planning optimization strategies. Finally, we have proposed a prototype that hybridizes NSGA-II with the local search operator including the ILP model, which has obtained 27.77% larger values of RHV than the standard MOEA. This strongly underscores the competitive advantage of integrating these mathematically approximated models into the metaheuristic strategy in order to solve the CSO problem in a bi-objective fashion aiming at reducing the energy consumption and enhancing the QoS provided to users in real-world networks.

After conducting a thorough experimentation with the standalone approximation models, future research will focus on several key aspects, primarily aimed at further developing the approximated models as local search operators to enhance the MOEA+LS, which is currently in a prototype stage. The first research direction involves enhancing the local search operator and evaluating its performance when integrated with different artificial intelligence based metaheuristics operating as global strategies, through more extensive computational experimentation. The second research line aims to conduct a comprehensive sensitivity analysis on the key parameters influencing the local search behavior within the metaheuristic framework, such as the probability of occurrence, the size of the sub-instances solved, and the time limit for the exact solver. A detailed exploration of these parameters will provide deeper insights into their impact on optimization performance. Finally, the computational experimentation framework will be expanded to accommodate larger and more complex instances, enabling a thorough assessment of the proposed approaches' scalability and robustness. This enlargement of the computational experimentation involves not only increasing problem size but also considering real-world constraints, such as fairness in resource allocation or stochastic demand variations, and different types of network configurations. This will further enhance the practical applicability of the proposed models but also the complexity of the underlying optimization problem.

# Acknowledgements

Diego Rossit was supported by the program “*Estancias para investigadores de reconocido prestigio en la UMA*” of the Vicerrectorado de Investigación y Transferencia of the Universidad de Málaga, Spain. Additionally, this work was partially supported by research project PGI 24/ZJ50 of the Universidad Nacional del Sur and PICT-2021-I-INVI-00217 of the Agencia I+D+i of Argentina. Francisco Luna, Jesús Galeano and Javier Carmona acknowledge partial support by the European Union NextGeneration EU/PRTR under grant the Nextsus project (TED2021-131699B-I00, MCIN/AEI/10.13039/501100011033, FEDER) and the Spanish Ministry of Science and Innovation via grant PID2020-112545RB-C54.

# Appendix A. Notations.

This Section presents the different notations used in the manuscript in Table A.1.

Table A1.1. Notation used.

| Notation | Description |
|---|---|
| Math Sets | |
| $\boldsymbol{\mathcal{U}}$ | Set of user equipments |
| $\boldsymbol{\mathcal{C}}$ | Set of cells |
| Math parameters | |
| $\boldsymbol{BigM_u}$ | Sufficiently large parameter |
| $\boldsymbol{BW/BW^c}$ | bandwidth of a cell / of cell $a$ |
| $\boldsymbol{d}$ | Euclidean distance to the corresponding sector at the base station |
| $\boldsymbol{GA}$ | Total gain of both antennas of a cell |
| $\boldsymbol{K}$ | exponent loss |
| $\boldsymbol{PA}$ | transmission losses in space |
| $\boldsymbol{Pn/Pn_a}$ | noise power of a cell / of cell $a$ |
| $\boldsymbol{Pr_{uc}}$ | Power received by the UE $u$ from cell $c$ |
| $\boldsymbol{PLoss}$ | global signal losses |
| $\boldsymbol{Pt}$ | transmitted power of a cell |
| $\boldsymbol{\lambda}$ | transmitted wavelength |
| Math Variables | |
| $\boldsymbol{a_{uc}}$ | (binary) 1 if UE $u$ is connected to cell $c$, 0 otherwise |
| $\boldsymbol{bw_u}$ | Bandwidth provided to the UE $u$ |
| $\boldsymbol{h_{ucc'}}$ | (auxiliary continuous) that represents product of variables $s_{c'}$ and $a_{uc}$. |
| $\boldsymbol{invSINR_u}$ | (continuous) is the inverted $SINR$ provided to a UE $u$ |
| $\boldsymbol{s_c}$ | (binary) 1 if cell $c \in \mathcal{C}$ is activated, 0 otherwise |
| $\boldsymbol{SINR_u}$ | (continuous) is the $SINR$ obtained for the UE $u$ |
| $\boldsymbol{y_{uc}}$ | (auxiliary continuous) that represents product of variables $SINR_u$ and $s_c$. |
| $\boldsymbol{z_{uc}}$ | (auxiliary continuous) that represents the product of variables $bw_c$ and $a_{uc}$ |
| Other notation | |
| BS | Base station |
| CSO | Cell switch-off problem |
| DLP | Direct linear programming model |
| ESP | Every Solution with probability strategy |
| $\boldsymbol{fr}$ | Operating frequency of the antenna |
| $\boldsymbol{G_{tx}}$ | Transmission gain of n antenna |
| ILP | Inverted linear programming model |
| QoS | Quality of service |
| SINR | Signal-to-interference-plus-noise ratio |
| MQP | MaxSINR quadratic programming model |
| NP-complete | Nondeterministic Polynomial-time complete |
| SQP | Simple Quadratic Programming model |
| LS | Local Search operator |
| MOEA | Multiobjective evolutionary algorithm |
| MOEA+LS | Multiobjective evolutionary algorithm hybridized with the local search operator |
| NLP | Mon-linear programming model |
| $\boldsymbol{PC}$ | Total power consumed by a group of cells |
| PPP | Poisson Point Process |
| RHV | Relative hypervolume |
| $\boldsymbol{PW_c}$ | Power consumed by each cell |
| UDNs | Ultra-dense networks |
| UE | User equipment |
| SA | Social attractor |
| $\boldsymbol{\lambda_u}$ | Density of UEs for instances creation |
| $\boldsymbol{\lambda_c}$ | Density of cells deployment |

## Appendix B. Algebraic transformation.

This Appendix presents the algebraic transformations of the diverse linear and quadratic models.

### *A.1. Direct Linear Programming (DLP) model*

The first way to linearize Eqs. (18) and (19) is to take advantage that the denominator

$$\sum_{c' \in \mathcal{C}(c)} Prx_{uc'} s_{c'} + Pn_c$$

is always positive, since at least the noise power term $Pn_c$ (see Eq. (6)) is positive. Then, starting from Eq. (19):

$$SINR_u \leq \frac{Pr_{uc} s_c}{\sum_{c' \in \mathcal{C}(c)} Pr_{uc'} s_{c'} + Pn_c} + (1 - a_{uc}) BigM_u, \qquad \forall\, u \in \mathcal{U}, c \in \mathcal{C}$$

We multiply both sides of the inequality by the positive denominator and move the term $(1 - a_{uc})BigM_u$ to the left side, yielding:

$$(SINR_u - (1 - a_{uc}) BigM_u) \left( \sum_{c' \in \mathcal{C}(c)} Pr_{uc'} s_{c'} + Pn_c \right) \leq Pr_{uc} s_c, \qquad \forall\, u \in \mathcal{U}, c \in \mathcal{C}$$

Next, applying the distributive property to the left-hand side product:

$$(SINR_u - BigM_u + BigM_u a_{uc}) \left( \sum_{c' \in \mathcal{C}(c)} Pr_{uc'} s_{c'} + Pn_c \right) \leq Pr_{uc} s_c, \qquad \forall\, u \in \mathcal{U}, c \in \mathcal{C}$$

Expanding the product, we get:

$$\begin{aligned}
SINR_u \sum_{c' \in \mathcal{C}(c)} Pr_{uc'} s_{c'} &- BigM_u \sum_{c' \in \mathcal{C}(c)} Pr_{uc'} s_{c'} + BigM_u a_{uc} \sum_{c' \in \mathcal{C}(c)} Pr_{uc'} s_{c'} \\
&+ Pn_c SINR_u - Pn_c BigM_u + Pn_c BigM_u a_{uc} - Pr_{uc} s_c \leq 0, \\
&\forall\, u \in \mathcal{U}, c \in \mathcal{C}
\end{aligned}$$

To linearize the products of variables, we apply the method proposed by Glover (1984) to replace the product of variables $SINR_u$ and $s_c$ with variable $y_{uc}$ and the product of variables $s_{c'}$ and $a_{uc}$ with variable $h_{ucc'}$ (where $c \neq c'$). Thus, the inequality becomes:

$$\begin{aligned}
\sum_{c' \in \mathcal{C}(c)} Pr_{uc'} y_{uc'} &- BigM_u \sum_{c' \in \mathcal{C}(c)} Pr_{uc'} s_{c'} + BigM_u \sum_{c' \in \mathcal{C}(c)} Pr_{uc'} h_{ucc'} + Pn_c SINR_u \\
&- Pn_c BigM_u + Pn_c BigM_u a_{uc} \leq Pr_{uc} s_c, \qquad \forall\, u \in \mathcal{U}, c \in \mathcal{C}
\end{aligned}$$

Grouping common terms yields:

$$\begin{aligned}
\sum_{c' \in \mathcal{C}(c)} &(Pr_{uc'} y_{uc'} + BigM_u Pr_{uc'} s_{c'} + BigM_u Pr_{uc'} h_{ucc'}) + Pn_c SINR_u - Pn_c BigM_u \\
&+ Pn_c BigM_u a_{uc} - Pr_{uc} s_c \leq 0, \qquad \forall\, u \in \mathcal{U}, c \in \mathcal{C}
\end{aligned}$$

This corresponds to Eq. (20).

Similarly, to linearize Eq. (18), we multiply both sides of the inequality by the denominator (which is strictly positive)

$$SINR_u \left( \sum_{c' \in \mathcal{C}(c)} Pr_{uc'} \, s_{c'} + Pn_c \right) \geq Pr_{uc} s_c, \qquad \forall \, u \in \mathcal{U}, c \in \mathcal{C}$$

Then, we apply the distributive property on the left-hand side and move all terms to one side of the inequality:

$$SINR_u \sum_{c' \in \mathcal{C}(c)} Pr_{uc'} s_{c'} + SINR_u Pn_c - Pr_{uc} s_c \geq 0, \qquad \forall \, u \in \mathcal{U}, c \in \mathcal{C}$$

Once more we replace the product of variables $SINR_u$ and $s_{c'}$ with variable $y_{uc'}$

$$\sum_{c' \in \mathcal{C}(c)} Pr_{uc'} y_{uc'} + SINR_u Pn_c - Pr_{uc} s_c \geq 0, \qquad \forall \, u \in \mathcal{U}, c \in \mathcal{C}$$

This final form corresponds to Eq. (20) in the main text.

## *A.1. Inverted Linear Programming (ILP) model*

This transformation allows linearization of the $SINR$ constraint by working with its inverse. Instead of maximizing $SINR$, we minimize $invSINR_u$, where from Eq. (2)

$$SINR_u = \frac{connected \; cell \; power}{interference \; power + noise \; power} \tag{2}$$

Then:

$$invSINR_u = \frac{interference \; power + noise \; power}{connected \; cell \; power}$$

In terms of the optimization models presented:

$$invSINR_u = \frac{\sum_{c' \in \mathcal{C}(c)} Pr_{uc'} s_{c'} + Pn_c}{Pr_{uc}}$$

To make the constraint work for all cases (including when $s_c = 0$), you add a $BigM'$ term to relax the constraint when needed.

$$invSINR_u^{min} \leq \frac{\sum_{c' \in \mathcal{C}(c)} Pr_{uc'} s_{c'} + Pn_c}{Pr_{uc}} + (1 - s_c) BigM', \qquad \forall \, u \in \mathcal{U}, c \in \mathcal{C}$$

If $s_c = 1$, right-hand side is the actual expression. If $s_c = 1$. right-hand side is large positive and the constraint becomes redundant.

Similarly, Eq. (29) represents the lower bound of $invSINR_u^{min}$. Thus, forces the constraint only when $a_{uc} = 1$ (user is connected to cell):

$$invSINR_u^{min} \geq \frac{\sum_{c' \in \mathcal{C}(c)} Pr_{uc'} s_{c'} + Pn_c}{Pr_{uc}} + (a_{uc} - 1) BigM'', \qquad \forall \, u \in \mathcal{U}, c \in \mathcal{C}$$

If $a_{uc} = 1$, right-hand side is the actual expression. If $a_{uc} = 1$. right-hand side is large negative and the constraint becomes inactive.

You need to make sure $BigM'$ and $BigM''$ are large enough to fully dominate the right-hand side of the inequality when relaxed. You define:

$$BigM' = BigM'' = \frac{\sum_{c' \in \mathcal{C}(c)} Pr_{uc'} + Pn_c}{Pr_{uc}}$$

This is the maximum value the expression can take, when all $s_{c'} = 1, \forall\ c' \in \mathcal{C}$.